%% file: paper.tex
\pdfoutput=1
\newcommand{\PaperTitle}{Who Chooses Post-Quantum? Hybrid Key Exchange on Inbound SMTP}

\documentclass[10pt,sigconf,letterpaper,nonacm]{acmart}
\usepackage{graphicx}
\usepackage{xspace}
\usepackage{xcolor}
\usepackage{booktabs}
\usepackage{array}
\usepackage{multirow}
\usepackage{enumitem}
\usepackage{tikz}
\usepackage[labelformat=simple]{subcaption}
\usepackage{makecell}
\input{macros}

\begin{document}

\title{\PaperTitle}

\author{Md. Sultanul Arifin}
\affiliation{%
  \institution{Virginia Tech}
  \country{USA}
}
\author{Taejoong Chung}
\affiliation{%
  \institution{Virginia Tech}
  \country{USA}
}

\begin{abstract}
\input{sections/abstract}
\end{abstract}

\maketitle

\input{sections/introduction}
\input{sections/background}
\input{sections/method}
\input{sections/deployment}
\input{sections/decides}
\input{sections/senders}
\input{sections/security}
\input{sections/validity}
\input{sections/related}
\input{sections/discussion}
\input{sections/conclusion}

\bibliographystyle{ACM-Reference-Format}
\bibliography{refs}

\appendix
\input{sections/appendix-ethics}
\input{sections/appendix-openscience}
\input{sections/appendix-genai}

\end{document}

%% file: macros.tex
\newcommand{\hybrid}{X25519\-MLKEM768\xspace}

\newcommand{\hrr}{HelloRetryRequest\xspace}
\newcommand{\HRR}{HRR\xspace}
\newcommand{\pone}{C1\xspace}   
\newcommand{\ptwo}{C2\xspace}   
\newcommand{\pthree}{C3\xspace} 
\newcommand{\preq}{R\xspace}    
\newcommand{\pfour}{C4\xspace}  
\newenvironment{packed_itemize}{
\begin{itemize}[leftmargin=*]
  \setlength{\itemsep}{3pt}
  \setlength{\parskip}{0pt}
  \setlength{\parsep}{0pt}
  \setlength{\topsep}{2pt}
}{\end{itemize}}
\newenvironment{packed_enumerate}{
\begin{enumerate}[leftmargin=*]
  \setlength{\itemsep}{3pt}
  \setlength{\parskip}{0pt}
  \setlength{\parsep}{0pt}
  \setlength{\topsep}{2pt}
}{\end{enumerate}}

%% file: sections/abstract.tex
Hybrid post-quantum key exchange (X25519MLKEM768) protects an SMTP hop against a passive adversary who records it now and decrypts it later, but only when the TLS handshake on that hop ends on it.
Whether it does depends on the receiving server and the sender's offer; support counts do not tell who chooses.
In this paper, we scan IPv4 mail-exchanger endpoints in 2026 and send ClientHellos that differ only in group order and key shares to every supporting endpoint.
Support grew more than fivefold, half the gain from three fleets.
Under a hybrid-first default offer, 8.93\% of TLS~1.3 endpoints chose the hybrid, almost exactly the supporters.
In our paired run, 73.5\% of supporting IPs preferred the hybrid whatever the client's order, mostly requesting it by HelloRetryRequest; 24.3\% followed the client.
Policy follows the TLS library; by fleet the split is about even, since most client-order fleets are single Stalwart servers; by domain, 99.24\% of those behind supporting servers are behind preferring ones.
The server thus decides for senders that omit the hybrid key share: the default Postfix~3.11 offer, hybrid first with only an X25519 share, obtains it at 8.67\% of TLS~1.3 endpoints, always after an extra round trip.

%% file: sections/introduction.tex
\section{Introduction}\label{sec:intro}

Most email crosses the Internet over SMTP connections between a sender's mail server and the receiver's mail exchanger (MX), protected, if at all, by opportunistic STARTTLS.
An adversary who records these connections today could decrypt them once a quantum computer breaks the elliptic-curve key exchange they use.
What is at risk, then, is the mail that is sent today.

Hybrid post-quantum key exchange counters this \emph{record-now-decrypt-later} threat.
It combines X25519 with ML-KEM-768 into one key exchange, \hybrid, and recent TLS libraries offer it by default~\cite{rfc10024,go124notes}.
Its guarantee, however, is narrow: it protects a message only against such a passive adversary, only on the hop where it is used, and only when the handshake on that hop ends on \hybrid.

Whether a handshake ends on \hybrid is decided in the TLS~1.3 handshake itself, and \emph{both} ends take part.
For a mail hop to be protected, each party must do its part:

\begin{packed_itemize}
\item \textbf{The receiving server} must support the hybrid and select it. TLS~1.3 lets the server pick one of the groups the sender lists~\cite{rfc9846}: the server may apply its own preference, or it may follow the sender's order.
\item \textbf{The sending server} must offer \hybrid. It lists its groups in order of preference and sends key shares for some of them~\cite{rfc9846}. If the server picks a group for which the sender sent no key share, it asks for one with a \hrr (\HRR), at the cost of a round trip.
\item \textbf{MTA software and TLS libraries} set the defaults on both sides: what a sender offers, and how a receiver selects.
\end{packed_itemize}

When either end falls short, the hop is not protected.
Asking who chooses post-quantum protection on SMTP therefore has two parts: \emph{who decides}, the server or the client, and \emph{what it costs the sender}.

Unfortunately, existing measurements cannot answer either part.
Measurements of mail servers count the servers that support the hybrid~\cite{schaumann2026smtppqc,loizou2026ukpqtls,park2026pqsmtp}.
On the web, Wickramasinghe et al.\ separated the group a server chooses by default from the groups it supports~\cite{wickramasinghe2026mindgap}, and Cloudflare observed that many origin servers accept an X25519 key share without requesting the hybrid~\cite{cloudflare2026autokex}.
None of these studies varies the order and key shares sent to the same server, so none can separate a server's preference from the client's order.
Under a probe that offers only the hybrid, or offers it first with its key share, a server that prefers the hybrid and a server that follows the client's order both answer with the hybrid.
On the mail servers we scan, 99.82\% of the endpoints that supported the hybrid had chosen it a day earlier when it was offered first with its key share, so such an offer reveals support and nothing about who decided.
Senders, however, differ, in part because the hybrid key share alone is 1,216 bytes~\cite{rfc10024}.
A default Postfix~3.11 sender lists the hybrid first but, as Cloudflare did toward origin servers~\cite{cloudflare2026autokex}, sends only an X25519 key share; rustls built without its post-quantum preference lists X25519 first; and three large senders tested by Park et al.\ offered no post-quantum group at all~\cite{postfixpostconf,rustls023notes,park2026pqsmtp}.
What such senders obtain depends on how servers decide, which support counts cannot reveal.

In this paper, we study who chooses \hybrid on the servers that receive email.
Specifically, we ask three questions:
(1)~how far has support for the hybrid spread, and through whom (\autoref{sec:deployment});
(2)~who decides whether a supporting server ends on the hybrid, the server by its own preference or the client by its order (\autoref{sec:decides}); and
(3)~what does each class of sender offer obtain from these servers, and at what cost (\autoref{sec:senders})?

To answer these questions, we scan the IPv4 addresses of MX hosts on port~25 from one vantage point.
We follow support for \hybrid over seven scans between May and November 2026, and we record which group servers choose under the default offer of current TLS libraries.
To separate the server's preference from the client's order, we send each server four ClientHellos that differ \emph{only} in group order and key shares, plus a fifth that offers \hybrid alone (\autoref{sec:background}).
Together, the answers show whether a server applies its own preference or follows the client's order, and whether it requests the hybrid with an \HRR.
We run these paired probes on every endpoint that supports or chose the hybrid, and we validate the probes on servers with known settings.
We report per-IP and per-fleet estimates side by side, where a \emph{fleet} groups endpoints by the domain in their SMTP banner as a proxy for an operator.
The per-IP share counts addresses and is dominated by a few large fleets, the per-fleet share counts deployments, and neither measures how much mail a server receives.

Our main findings are as follows:

\begin{packed_itemize}
\item \textbf{Support grew more than fivefold, half of the gain through three fleets.}
Between May and November 2026, the endpoints that support \hybrid grew from 15,796 to 85,851, a factor of 5.43.
Three fleets that each gained most of their supporters within a single interval account for 51.65\% of the net gain (\autoref{sec:deployment}).
\item \textbf{Under the default offer, the rate of choosing differs sharply by software.}
On November~1, 2026, 8.93\% of TLS~1.3 endpoints chose the hybrid, almost exactly its supporters.
Stalwart chose it on 75.81\% of its TLS~1.3 endpoints and Postfix on 2.02\%, and all 259 Microsoft~365 endpoints we scanned ended on P-384.
Within one MTA, the rate follows the version in the banner: among Exim endpoints without a cPanel banner, 0.26\% chose the hybrid below Exim~4.99 and 10.10\% at Exim~4.99 or later (\autoref{sec:deployment}).
\item \textbf{By domain, a few providers carry the hybrid.}
For 14.80\% of the domains whose mail a provider hosts, every address of the most-preferred MX hosts chose the hybrid, against 1.48\% of the domains with an MX host under their own name.
Without the ten providers that contribute most, the share is 1.35\% (\autoref{sec:deployment}).
\item \textbf{Most supporting IPs prefer the hybrid, but about half of the fleets follow the client.}
In our paired run of November~16, 73.5\% of supporting IPs (55.6--82.9\% when fleets are resampled) choose the hybrid whatever the client lists first and also support X25519, and nearly all of the preferring servers request it with an \HRR when the client sent no share for it.
Another 24.3\% follow the client's order.
By fleet, however, the split is 46.5\% against 51.9\%, because most client-order fleets are a single endpoint running Stalwart, whose documentation leaves the choice to the client~\cite{stalwartdocs}.
By domain, 99.24\% of the domains whose most-preferred MX addresses are all supporting IPs are served only by servers that prefer the hybrid (\autoref{sec:decides}).
\item \textbf{The sender's offer decides the rest.}
Only a sender that lists the hybrid first and sends both key shares obtains it at every supporting server without adding a round trip or failing elsewhere.
Listing X25519 first lowers the estimated reach to 6.76\% of TLS~1.3 endpoints.
The default Postfix~3.11 offer, which lists the hybrid first but sends only an X25519 key share, obtains the hybrid at 8.67\% of them, each time after an \HRR.
Requiring the hybrid fails at every server limited to TLS~1.2, which made up 20.00\% of successful handshakes (\autoref{sec:senders}).
\item \textbf{The hybrid is only one property of the hop.}
The hybrid covered 5.32\% of the answering MX endpoints on November~1, while 8.38\% of them offered no STARTTLS, and more than half of the servers that supported the hybrid in August still accepted static RSA (\autoref{sec:security}).
\end{packed_itemize}

We make three contributions:
(1) a method that separates server preference from client order on live SMTP servers, validated on servers with known settings;
(2) a seven-scan view of hybrid support on IPv4 MX servers and a snapshot of what they choose under the default offer, by fleet, software, banner version and mail-hosting provider; and
(3) an analysis of what each class of sender offer obtains from these receivers, and of which parties could change it.

Overall, our results describe receivers; combined with what is documented about senders, they point to a few parties whose choices decide whether a message crosses the sender-to-MX hop under \hybrid.
Receivers set the ceiling, and the sender's offer decides how much of it a sender reaches and at what cost.
We therefore discuss, without having evaluated them, the changes that each party could make (\autoref{sec:discussion}): MTA maintainers and large senders could adopt the hybrid-first offer with both key shares, MTAs that follow the client's order could add a server-side preference, and Microsoft~365 could enable the hybrid.

%% file: sections/background.tex
\section{Background}\label{sec:background}

In this section, we explain how a TLS~1.3 handshake settles on a key-exchange group, what hybrid key exchange adds, and what it protects on SMTP, where the sending server is the TLS client and the receiving server the TLS server.

\subsection{Choosing a key-exchange group in TLS~1.3}
A TLS~1.3 client lists the key-exchange \emph{groups} it supports in the supported\_groups extension, in its order of preference, and sends \emph{key shares} for some of them in the key\_share extension~\cite{rfc9846}.
The server picks one group from the client's list.
The specification leaves this choice to the server: it may pick the first group of the client's list that it also supports, \emph{following the client's order}, or rank the groups by its own list and apply a \emph{server preference}.

\begin{figure}[t]
\centering
\small
\input{figures/fig1_handshake}
\caption{\textbf{The server picks the group; a missing key share costs a round trip.} After STARTTLS, the sender lists its groups in its order of preference and sends key shares for some of them, here \hybrid (H) first with a key share for X25519 (X) only. A server that selects H asks for its key share with a \hrr (dashed) before it answers; a server that selects X answers at once.}
\Description{A message sequence between a sender and a receiving mail exchanger: EHLO and STARTTLS, a ClientHello that lists the hybrid first but carries only an X25519 key share, a HelloRetryRequest for the hybrid, a second ClientHello with the hybrid key share, the ServerHello, and the mail session.}
\label{fig:handshake}
\end{figure}
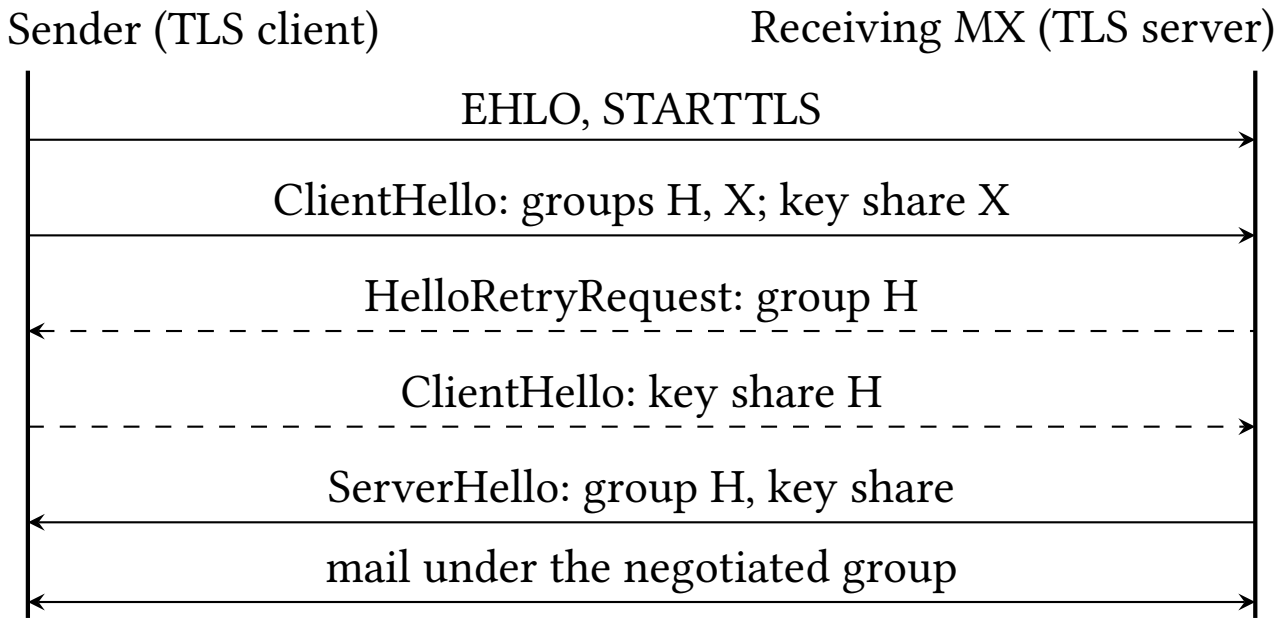

If the client already sent a key share for the chosen group, the server completes the exchange in its first flight.
If it did not, the server answers with a \hrr (\HRR) that names the group, and the client must send a second ClientHello with the requested key share, which costs one round trip (\autoref{fig:handshake}).
Note that the \HRR is not a policy of its own: under either policy, a server may \emph{ask} by \HRR for a group that has no key share, or \emph{take} one among the key shares sent.

\subsection{Hybrid key exchange}
\hybrid combines X25519 with ML-KEM-768~\cite{fips203} so that the shared secret stays confidential as long as either component is unbroken~\cite{rfc10024}.
Recent TLS libraries offer it by default and list it first; Go~1.24, for example, puts \hybrid ahead of X25519 and sends key shares for both~\cite{go124notes,gosrc}.
We call a ClientHello with this order and these two key shares the \emph{default offer}.

\begin{figure}[t]
\small
\centering
\setlength{\tabcolsep}{2.5pt}
\begin{tabular}{@{}l l c c c c c c@{}}
\toprule
  & & \multicolumn{2}{c}{Preference} & \multicolumn{2}{c}{Client order} & Classical & No \\
\cmidrule(lr){3-4}\cmidrule(lr){5-6}
Probe & Order; shares & asks & takes & asks & takes & pref. & support \\
\midrule
\pone & H,X; H+X & H & H & H & H & X & X \\
\ptwo & X,H; X+H & H & H & X & X & X & X \\
\pthree & X,H; X & H$^{\circlearrowleft}$ & X & X & X & X & X \\
\pfour & H,X; X & H$^{\circlearrowleft}$ & X & H$^{\circlearrowleft}$ & X & X & X \\
\preq & H; H & H & H & H & H & H & fail \\
\bottomrule
\end{tabular}
\caption{\textbf{\pone--\pfour separate the policies; \preq separates support from its absence.} Group negotiated by each server policy for each probe (order of groups; key shares; H: \hybrid; X: X25519 or another classical group; H$^{\circlearrowleft}$: \hybrid after an \HRR). A server that \emph{asks} requests a missing key share by \HRR; one that \emph{takes} selects among the key shares sent. \pone is the default offer.}
\Description{A table of five probes (rows) and six server policies (columns), showing the group each policy negotiates.}
\label{fig:probes}
\end{figure}

Unfortunately, the default offer alone cannot show who decided: a server that follows the client's order and a server that prefers the hybrid return the same answer.
\autoref{fig:probes} lists the group that each server policy (columns) ends on for our five probes (rows; \autoref{sec:method}): under the default offer (\pone), the first four columns end on the hybrid.
Listing X25519 first (\ptwo) separates the servers that follow the client's order, which now return X25519, from those that prefer the hybrid.
Sending only an X25519 key share shows whether a server asks for the group it selects by \HRR or takes the share that was sent: \pthree for servers that prefer the hybrid, and \pfour, which lists the hybrid first, for those that follow the client.
Offering \hybrid alone (\preq) separates the servers that support it from those that do not.

\subsection{What the hybrid protects on SMTP}
A sending MTA that finds STARTTLS in the receiving MX's EHLO response upgrades the connection, but by default it neither authenticates the server nor insists on TLS~\cite{rfc3207}.
MTA-STS~\cite{rfc8461} and DANE~\cite{rfc7672} let a receiving domain demand authenticated TLS; neither can require a key-exchange group.

Hybrid key exchange protects a message against a passive adversary who records the sender-to-MX connection today and breaks X25519 later, and only when the handshake on that hop ends on \hybrid.
This guarantee has three limits.
\emph{First}, it covers that one hop, not storage or later relays.
\emph{Second}, it adds nothing against an active attacker on opportunistic STARTTLS, who can strip the STARTTLS offer or present a certificate of their own whatever group the real server would choose; resisting that attacker requires authenticated, enforced TLS such as MTA-STS or DANE.
\emph{Third}, server authentication stays classical in every handshake we observe, and a client like ours, which offers no post-quantum signature scheme, could not observe post-quantum certificates.

In summary, a message crosses the hop under the hybrid only if the receiving server supports and selects \hybrid, which can depend on the sender's order and key shares.
We next describe how we measure each.

%% file: figures/fig1_handshake.tex
\begin{tikzpicture}[x=1pt, y=1pt, >=stealth, font=\small]
  \node[anchor=south west, inner sep=1pt] at (0,2) {Sender (TLS client)};
  \node[anchor=south east, inner sep=1pt] at (241,2) {Receiving MX (TLS server)};
  \draw[thick] (5,0) -- (5,-103);
  \draw[thick] (236,0) -- (236,-103);
  \draw[->] (5,-13) -- node[above, inner sep=1.5pt] {EHLO, STARTTLS} (236,-13);
  \draw[->] (5,-31) -- node[above, inner sep=1.5pt] {ClientHello: groups H, X; key share X} (236,-31);
  \draw[<-, dashed] (5,-49) -- node[above, inner sep=1.5pt] {HelloRetryRequest: group H} (236,-49);
  \draw[->, dashed] (5,-67) -- node[above, inner sep=1.5pt] {ClientHello: key share H} (236,-67);
  \draw[<-] (5,-85) -- node[above, inner sep=1.5pt] {ServerHello: group H, key share} (236,-85);
  \draw[<->] (5,-100) -- node[above, inner sep=1.5pt] {mail under the negotiated group} (236,-100);
\end{tikzpicture}

%% file: sections/method.tex
\section{Data and Method}\label{sec:method}

Our goal is to tell, from the outside, who decides whether a mail server's handshake ends on \hybrid.
To this end, we collect three kinds of data: scans that follow support for the hybrid over time, a snapshot of what servers choose under the default offer, and paired probes that vary the offer to the same server.
\autoref{tab:datasets} lists each with its date, its offer and the number of endpoints that answered.
We describe the scans, then the paired probes, and finally how we label and count servers and validate the probes.

\subsection{Scans}

We scan port~25 of every IPv4 address in a daily list of mail-exchanger addresses, which we derive from OpenINTEL's MX measurements~\cite{vanrijswijk2016openintel}.
The list held 3,087,989 addresses on November~5, 2026; we call each address an \emph{endpoint}.
Every endpoint receives one connection attempt per day from a single vantage point, a university network in the United States.
The scanner speaks SMTP up to STARTTLS, completes the TLS handshake and closes the connection; it never sends a message.
A daily \emph{profile} fixes the ClientHello, and the profiles rotate from day to day.

\input{tables/datasets}

\paragraph{Support scans}
The support profile offers only \hybrid, so a server completes a TLS~1.3 handshake only if it supports the hybrid.
We use the seven scans of this profile between May~16 and November~7 to measure support over time (\autoref{sec:deployment}).
Note that a support scan misses servers that do not answer in time, so its counts are lower bounds.

\paragraph{Default-offer snapshot}
The default-offer profile sends the default offer (\autoref{sec:background}): five groups (\hybrid, X25519, P-256, P-384 and P-521), with key shares for the first two.
We use the default-offer scan of November~1 as our snapshot of what servers choose under that offer.

\subsection{Paired probes}

To separate server preference from client order, we send the same server the five ClientHellos of \autoref{fig:probes}: \pone--\pfour differ only in group order and key shares, and \preq offers \hybrid alone, over TLS~1.3 only.
The following steps detail the \emph{paired run} of November~16.

\begin{packed_enumerate}
\item We selected the \emph{candidates}: the 87,968 endpoints that completed the hybrid in a further support scan on November~15 together with the 94,801 that chose it in a further default-offer scan on November~9, which leaves 99,235 endpoints after one opt-out. We probed every candidate.
\item As a control, 20,000 endpoints without hybrid support received \pone and \preq, which shows how servers without the hybrid answer these offers.
\item Every candidate first received \pfour, and then \pone--\pthree and \preq in one of four balanced orders, one probe per round, with at most 2.0 new connections per second in any /16, so these four probes span 8.5~hours.
\item A last round repeated \ptwo and \pthree for a random sample and re-probed endpoints with rare or partial answers (\autoref{sec:decides}).
\end{packed_enumerate}

In total, the run made 542,777 connection attempts over 14.2~hours.
Two earlier runs, on November~7 and November~15, probed at most 500 candidates in each /16 (63,896 and 66,704 probed candidates) and weighted the others back; we use them only to check the estimates and the labels (\autoref{sec:decides}).

\subsection{Labels and estimates}

\paragraph{Labels}
We assign a server a policy when \pone--\pthree and \preq all gave an informative answer and these answers match one policy of \autoref{fig:probes}; the two client-order columns differ only under \pfour, which then splits them.
Note that a server that prefers the hybrid but does not support X25519 would show the same answers without having any choice.
We therefore check X25519 support, taken from the groups the server lists in its EncryptedExtensions or, if it lists none, from the X25519-only scan of November~10.

\paragraph{Per-IP shares}
Since every candidate was probed, a per-IP share is a share of the endpoints whose complete answers show hybrid support, each counted once.
For the candidates with incomplete answers, we report bounds (\autoref{sec:decides}).

\paragraph{Fleets}
Per-IP shares describe how many addresses behave one way, so one fleet with many addresses dominates them.
We therefore also report per-\emph{fleet} estimates: we group endpoints by the registered domain in their SMTP \emph{banner}, the greeting that opens a connection and holds the server's host name (64,956 of the endpoints whose answers show hybrid support), else by that of their certificate (29,957), else by origin AS (1,191), into 41,399 fleets.
A fleet takes the policy of the majority of its endpoints.
A bootstrap with 2,000 draws gives the uncertainty of the per-IP share when whole fleets are resampled.

\paragraph{Software}
We identify MTA software and, where shown, its version and a distribution tag such as ``Ubuntu'' by an ordered list of patterns on the banner.
Exim behind a cPanel banner is a separate class; ``Exim'' alone means the rest.
Exim shows a version on 86.23\% of its TLS~1.3 endpoints in the snapshot, Postfix on 0.20\%.
To follow version changes, we compare each endpoint's banner in the snapshot with that in the default-offer scan of October~25.\footnote{That scan did not log the negotiated group; we take support before and after a change from the support scans.}

\paragraph{Providers and mail hosting}
We identify large providers by their MX host names in our weekly DNS lookups of the com, net, org and se zones, here those of November~9 (\autoref{sec:deployment}).
To relate servers to the domains they serve, we add MX lookups for the names in 751 other generic-TLD zone files of the same day (resolved November~15), which gives 102,718,987 registered domains with an MX host in all; we consider the 98,895,876 whose most-preferred MX hosts have a public IPv4 address.
As in earlier work~\cite{lee2022dane,ashiq2025mtasts}, we treat a registered domain or an address that serves the MX of at least 50 domains as a provider, and call a domain \emph{provider-hosted} when its most-preferred MX hosts lie under such a name or on such an address.
A domain has an \emph{own-name MX} when these hosts lie under its own name on addresses that serve fewer; we leave out the domains that fit neither class.
Note that an own-name MX suggests, but does not show, that the domain's owner runs the server: 34.35\% of the TLS~1.3 endpoints behind such hosts carry a provider's name in their banner.

Each of these inferences rests on an assumption that we did not test: that a fleet is run by one operator, that the banner, which an operator can edit, names the software and its version, that an address of a provider's MX host is that provider's server, and that a name or address shared by 50 domains marks a provider.
None of them identifies an operator's decision; we use them only to group endpoints.

\subsection{Validation}

We checked the probes and the classifier on loopback servers whose policy we set.
\emph{First}, 16 configurations of OpenSSL~3.5, Go~1.26 and rustls~0.23 each received the label that their settings imply.
\emph{Second}, a full day of the deployed scanner against 75 loopback backends passed all 393 checks of the expected labels.
In addition, offline tests compare the ClientHello of every profile with stored references.

The Ethics appendix describes the load of these measurements and our safeguards.
We first ask how far support for the hybrid has spread.

%% file: tables/datasets.tex
\begin{table*}[t]
\small
\caption{\textbf{Data.} Scans of 2026: endpoints with an answer (rows), TLS~1.3 handshakes and handshakes that ended on \hybrid; for the support scans, the lowest and the highest count of the seven scans. The paired runs list candidates, probed candidates and the endpoints whose answers show hybrid support (PQ-capable) instead. Each scan used the address list of two days earlier (3,087,644 addresses for November~1, 3,087,989 for November~7).}
\label{tab:datasets}
\setlength{\tabcolsep}{3pt}
\begin{tabular}{@{}l l l r r r@{}}
\toprule
Data & Date & Offer & Rows & TLS 1.3 & Hybrid \\
\midrule
Support scans & May~16--Nov.~7 & hybrid only & 1,398,433--1,494,593 & 15,796--85,851 & = TLS~1.3 \\
Default-offer snapshot & Nov.~1 & default offer & 1,704,545 & 1,014,831 & 90,672 \\
Paired run & Nov.~16 & \pone--\pfour, \preq & 99,235 cand. & 99,235 probed & 96,104 PQ-cap. \\
Earlier paired runs & Nov.~7; Nov.~15 & \pone--\pthree, \preq & 96,514; 99,236 cand. & 63,896; 66,704 probed & 61,675; 64,522 PQ-cap. \\
\bottomrule
\end{tabular}
\end{table*}

%% file: sections/deployment.tex
\section{How Far, and Through Whom?}\label{sec:deployment}

Before asking who decides, we establish how many servers could choose the hybrid at all, through which fleets support arrived, and whether supporting servers end on the hybrid when a sender offers it first.
In this section, we first follow support over seven scans, and then examine what servers choose under the default offer.

\subsection{Support over seven scans}

Support grew from 15,796 endpoints on May~16, 2026 to 85,851 on November~7, a factor of 5.43.
Relative to the endpoints that completed TLS~1.3 in a nearby default-offer scan, support rose from 1.82\% to 8.46\%, a factor of 4.65.

\begin{figure}[t]
\centering
\includegraphics[width=\columnwidth]{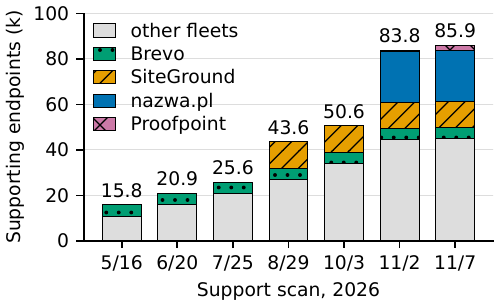}
\caption{\textbf{Three fleets arrived in large steps.} Endpoints that completed a TLS~1.3 handshake under the hybrid-only offer in each support scan of 2026 (thousands), split by fleet. Scans are 35 days apart until October~3, then 30 and 5 days.}
\Description{Stacked bars for seven scans. Total support rises roughly fivefold. SiteGround appears between the July and August scans, nazwa.pl between the October and early November scans, and Proofpoint between the last two scans.}
\label{fig:support}
\end{figure}

Did support spread through many servers one at a time, or through a few large fleets?
\autoref{fig:support} plots the supporters of each scan, split by fleet (\autoref{sec:method}); we make three observations.

\emph{First}, the growth did not arrive evenly: three fleets each gained most of their supporters within a single interval.
We count net gains: supporters in one scan minus those in the scan before.
Between the July and August scans, support grew by 17,971 endpoints, and SiteGround gained 11,781 (65.56\% of the growth).
Between October~3 and November~2, support grew by 33,213, and nazwa.pl gained 22,406 (67.46\%).
In the last five days of the series, support grew by 2,030, and the Proofpoint fleet gained 1,730 (85.22\%).
Over all six intervals, these three fleets gained 36,182 of the 70,055 additional supporters (51.65\%).
Note that the scans cannot tell when within an interval, or why, a fleet switched.

\emph{Second}, no fleet stands out in the three other intervals.
There, the other fleets of \autoref{fig:support} gained 5,197, 4,902 and 7,170 supporters, slightly more than the growth of 5,100, 4,730 and 7,011, mainly because Brevo shrank.
No single fleet gained more than 773.

\emph{Third}, concentration predates our series.
In the first scan, Brevo alone already accounted for 5,168 of the 15,796 supporters (32.72\%).

\paragraph{Do supporters go back?}
Supporters rarely went back: of the 13,222 endpoints that supported in May and answered in all four scans until August, 12,886 supported in every one (97.46\%).
Similarly, of the 80,384 endpoints that chose the hybrid on November~1 and answered the support scan six days later, 80,009 completed it again (99.53\%).

\subsection{Choice under the default offer}

Support shows what a sender that offers only the hybrid can obtain.
Most senders also offer classical groups, so we next ask what servers choose under the default offer, using the snapshot of November~1, 2026 (\autoref{sec:method}).

We find that 90,672 of the 1,014,831 TLS~1.3 endpoints in the snapshot chose \hybrid (8.93\%; 95\% CI 8.88--8.99\%).
The hybrid can reach only TLS~1.3 endpoints, which are 80.00\% of the 1,268,519 endpoints that completed a TLS handshake in the snapshot.

Under the default offer, the endpoints that chose the hybrid are almost exactly the ones that support it.
Of the 82,341 endpoints that supported the hybrid the next day and completed TLS~1.3 in the snapshot, 82,196 had chosen it (99.82\%).
Conversely, of the 82,365 endpoints that chose it and answered the next day's support scan, 82,196 supported it (99.79\%).

\input{tables/who}

The rate of choosing the hybrid differs sharply by MTA and provider.
\autoref{tab:who} lists, for each software class (upper rows) and each large provider (lower rows), its TLS~1.3 endpoints in the snapshot and the share that chose the hybrid; we return to its right-hand columns in \autoref{sec:decides}.
We make four observations.

\emph{First}, Stalwart (75.81\%), Haraka (72.13\%), Brevo (100.00\%) and KumoMTA (99.93\%) chose the hybrid on most of their TLS~1.3 endpoints.
\emph{Second}, Postfix (2.02\%) and Exim (5.61\%) rarely did, although they run 351,159 and 90,999 of the TLS~1.3 endpoints.
Exim behind a cPanel banner (164,042 endpoints) chose it on 8.54\%: all 11,704 SiteGround endpoints of this class did, and the other 152,338 chose it on 1.52\%.

\emph{Third}, the named software classes do not account for all choosers: a third of TLS~1.3 endpoints (333,457) have a banner in which our rules identify no software, and 9.85\% of them chose the hybrid.

\emph{Fourth}, among large providers identified by their MX host names, every Google endpoint that answered (88; 127 Google MX addresses are in our list) and every Yahoo endpoint (35) chose the hybrid.
In contrast, we did not observe the hybrid at any of the 259 Microsoft~365 endpoints: all ended on P-384.
Under the default offer, P-384 requires an \HRR by construction, since that offer carries no P-384 key share.

\paragraph{Does the choice vary within the same software?}
Postfix and Exim rarely chose the hybrid (second observation), but their endpoints do not behave alike: the choice co-occurs with the version and the distribution tag in the banner (\autoref{sec:method}).
We make three observations.
\emph{First}, for Exim without the cPanel banner (``Exim (other)'' in \autoref{tab:who}), the share steps up at Exim~4.99, so we split the endpoints that show an Exim~4 version there.
Below Exim~4.99, 108 of the 42,292 TLS~1.3 endpoints chose the hybrid (0.26\%).
At Exim~4.99 or later, 3,489 of 34,544 did (10.10\%), or 8.31\% without the largest fleet.
Among the 689 Postfix endpoints that show a version, too few to speak for the MTA, Postfix~3.11 chose it on 97 of 124, older releases on 1 of 554 and later ones on 7 of 11.

\emph{Second}, endpoints whose version changed show the same step.
Of the 386 TLS~1.3 endpoints of this class whose banner moved from below Exim~4.99 to Exim~4.99 or later between October~25 and November~1, 32 chose the hybrid (8.29\%), against 100 of the 40,718 that stayed below (0.25\%).
Of the 327 whose banner kept its host name, and thus likely the same server, 24 did (7.34\%).
In the support scans, 4 of the 386 completed the hybrid on October~3 and 30 on November~2, against 78 and 87 of the 40,718 that stayed below.

\emph{Third}, the version alone does not account for the choice.
Behind a cPanel banner, 146,451 TLS~1.3 endpoints show Exim~4.99 or later, and 1,995 of them chose the hybrid (1.36\%), against 10.10\% without that banner.
SiteGround's banners show no version, so this share is near the 1.52\% of the cPanel class without SiteGround, not its 8.54\%.
Without the cPanel banner, none of the 204 Ubuntu-tagged Exim~4.99.1 endpoints chose it, against 11.57\% of the 3,017 untagged ones outside the largest fleet: Ubuntu builds Exim with GnuTLS, whose default has no hybrid group~\cite{ubuntuexim4,gnutlspriority}.

Exim's low rate in \autoref{tab:who} is thus an average over old and new installations rather than a property of the MTA.\footnote{The version in a banner stands for the whole installation, not for Exim alone: 77 of the 386 endpoints that moved also went from TLS~1.2 to TLS~1.3.}

\paragraph{Does it matter who hosts a domain's mail?}
A provider's servers choose for every domain that they host.
We therefore compare provider-hosted domains with domains that have an own-name MX (\autoref{sec:method}), and make three observations.

\emph{First}, by domain, the provider-hosted ones are ahead.
For 14.80\% of the 92,862,012 provider-hosted domains, every address of the most-preferred MX hosts chose the hybrid in the snapshot of November~1, against 1.48\% of the 5,209,950 domains with an own-name MX.
Both are lower bounds, because some addresses failed, gave no answer or are missing from our address list; if every missing address chose the hybrid and none that failed or gave no answer did, the shares would be 32.85\% and 3.30\%.

\emph{Second}, this lead belongs to a few providers.
One registrar's hosts, named as mail forwarders, alone serve 50.82\% of the provider-hosted domains at which every address chose the hybrid, and without the ten providers that contribute most, the share is 1.35\%.
At most providers, no endpoint chose the hybrid: of the 531 with at least ten TLS~1.3 endpoints in the snapshot, 465 had none that chose it, and 13 had at least 90\%.

\emph{Third}, by server, the two groups are close.
Of the 82,018 TLS~1.3 endpoints behind provider-hosted domains, 6.29\% chose the hybrid, against 7.70\% of the 439,241 behind own-name MX hosts.
The latter differ far more by software: Postfix chose the hybrid on 1.42\% of them and Stalwart on 66.69\%.

Note that a domain is not a unit of mail, and that the zone files hold no country-code TLD except se: 357,855 of the TLS~1.3 endpoints are the MX host of no domain in them.

In summary, support for the hybrid grew more than fivefold over the seven scans, about half of the gain through three fleets, and under the default offer supporting servers almost always end on the hybrid.
Whether they chose it or merely accepted the client's first choice is the question of \autoref{sec:decides}.

%% file: tables/who.tex
\begin{table*}[t]
\small
\caption{\textbf{Under the default offer, the rate of choosing the hybrid differs sharply by MTA and provider.} Columns 2--4: TLS~1.3 endpoints in the default-offer snapshot of November~1, 2026 and the share that chose \hybrid (Wilson 95\% CI). Columns 5--7: paired run of November~16, share of supporting IPs (\autoref{sec:decides}) that prefer the hybrid (any X25519 status, so \emph{all} reads 75.71 rather than the 73.5\% with X25519 confirmed in \autoref{tab:policy}) or follow the client's order, and their number $n$. Part of Proofpoint's fleet switched between the support scans of November~2 and November~7 (\autoref{sec:deployment}), so its choice share of November~1 is low. Software classes come from the SMTP banner (classes with at least a thousand TLS~1.3 endpoints); providers from MX host names in our DNS data of November~9, counting only provider addresses in our address list. Policy shares are left out below thirty endpoints; \emph{all \HRR}: all request the hybrid by \HRR.}
\label{tab:who}
\setlength{\tabcolsep}{4.5pt}
\begin{tabular}{@{}l r r r r r r@{}}
\toprule
 & \multicolumn{3}{c}{Default offer, 11-01} & \multicolumn{3}{c}{Paired run, 11-16} \\
\cmidrule(lr){2-4}\cmidrule(lr){5-7}
Software / provider & TLS 1.3 & Hybrid \% & 95\% CI & Pref.\ \% & Order \% & $n$ \\
\midrule
Postfix & 351,159 & 2.02 & 1.97--2.06 & 90.83 & 9.17 & 7,243 \\
Exim (cPanel banner) & 164,042 & 8.54 & 8.41--8.68 & 100.00 & 0.00 & 14,050 \\
Exim (other) & 90,999 & 5.61 & 5.47--5.77 & 99.82 & 0.18 & 5,469 \\
Stalwart & 23,322 & 75.81 & 75.25--76.35 & 0.01 & 99.99 & 19,941 \\
Proofpoint & 12,778 & 2.71 & 2.44--3.00 & 100.00 & 0.00 & 2,469 \\
Haraka & 6,896 & 72.13 & 71.06--73.17 & 100.00 & 0.00 & 3,598 \\
MailEnable & 5,934 & 0.10 & 0.05--0.22 &  &  & 2 \\
Sendmail & 5,627 & 3.50 & 3.05--4.01 & 98.86 & 1.14 & 176 \\
Brevo & 4,718 & 100.00 & 99.92--100.00 & 100.00 & 0.00 & 4,701 \\
Kerio Connect & 3,141 & 0.10 & 0.03--0.28 &  &  & 2 \\
OpenSMTPD & 2,795 & 21.00 & 19.53--22.55 & 0.65 & 99.35 & 774 \\
IceWarp & 1,587 & 0.06 & 0.01--0.36 &  &  & 2 \\
KumoMTA & 1,350 & 99.93 & 99.58--99.99 & 0.00 & 100.00 & 692 \\
Exchange (on premises) & 1,145 & 2.18 & 1.48--3.20 &  &  & 24 \\
unidentified banner & 333,457 & 9.85 & 9.75--9.95 & 96.40 & 3.58 & 35,131 \\
\midrule
all & 1,014,831 & 8.93 & 8.88--8.99 & 75.71 & 24.28 & 96,104 \\
\midrule
\multicolumn{7}{@{}l}{\emph{Providers, by MX host name}} \\
Microsoft 365 & 259 & 0.00 & 0.00--1.46 &  &  & 0 \\
Google & 88 & 100.00 & 95.82--100.00 & all \HRR & 0 & 90 \\
Yahoo & 35 & 100.00 & 90.11--100.00 & all \HRR & 0 & 34 \\
Proofpoint & 10,002 & 2.28 & 2.00--2.59 & all \HRR & 0 & 1,758 \\
Mimecast & 74 & 0.00 & 0.00--4.94 &  &  & 0 \\
Cisco Secure Email & 1,228 & 0.00 & 0.00--0.31 &  &  & 0 \\
\bottomrule
\end{tabular}
\end{table*}

%% file: sections/decides.tex
\section{Who Decides?}\label{sec:decides}

Under the default offer, a server that supports the hybrid almost always ends on it (\autoref{sec:deployment}).
That offer lists \hybrid first and sends its key share, so it cannot tell a server that prefers the hybrid from one that simply follows the client's order.
In this section, we answer our second question: does a supporting server apply its own preference, or does it follow the order in the ClientHello?
Using the paired run of November~16 (\autoref{sec:method}), we count the two policies per IP, fleet and domain, examine what separates the two groups of servers, and check how stable the labels are.

\subsection{Server preference or client order}

Of the 99,235 candidates, 96,244 (96.99\%) gave an informative answer to \pone--\pthree and \preq.
Of these, 96,104 answered in a way that requires support for the hybrid; we call them \emph{PQ-capable}, and \emph{supporting IPs} below means these endpoints.
Unless we say otherwise, shares are per IP, over these endpoints (\autoref{sec:method}).

\input{tables/policy}

\autoref{tab:policy} summarizes the policies we observe: its upper panel splits the supporting IPs by who decides, and its lower panel shows whether they ask for a group that has no key share.
We make three observations.

\emph{First}, most supporting IPs decide by the server's own preference.
We find that 73.5\% of them choose the hybrid whichever group the client lists first.
These servers also support X25519, so their choice is a preference rather than the lack of an alternative.
Another 2.2\% of supporting IPs prefer the hybrid but have unknown X25519 support, and 0.02\% lack X25519.
Counting them as well, 75.7\% of supporting IPs prefer the hybrid.

\emph{Second}, nearly all of the preferring servers enforce their preference.
Recall that \pthree sends only an X25519 key share, so a server that prefers the hybrid has to ask for it.
We observe that 73.7\% of supporting IPs (any X25519 status) answer \pthree with a \hrr for \hybrid.
In contrast, 2.0\% choose the hybrid only when its key share was sent and otherwise take X25519.
The \HRR is therefore the common way in which servers enforce their preference, and it costs the sender a round trip (\autoref{sec:senders}).

\emph{Third}, another 24.3\% of supporting IPs follow the client: they return the hybrid under \pone and X25519 when X25519 is listed first (\ptwo, \pthree).
Under \pfour, which lists the hybrid first but sends only an X25519 key share, 23.3\% of supporting IPs ask for the hybrid by \HRR and 0.9\% take the X25519 key share.
Only 7 endpoints, 0.007\% of supporting IPs, prefer a classical group over the hybrid.

The 73.5\% does not hinge on how we count endpoints with incomplete answers or unknown X25519 support: counting each in the least and the most hybrid-preferring way bounds it between 73.0\% and 75.8\%.

\subsection{IPs, fleets and domains}

The IP view counts a deployment once per address it runs.
To count endpoints that are likely run together only once, we group them into fleets (\autoref{sec:method}).
By fleet, the picture changes: the split is about even.
The majority of endpoints prefers the hybrid in 46.5\% of the 41,399 fleets and follows the client in 51.9\% (last column of \autoref{tab:policy}).
Two features of the population open this gap.

On one side, most client-order fleets are a single endpoint running Stalwart.
Stalwart answers on 19,940 of the 23,338 client-order endpoints (85.4\%).
It is the most common software in 89.1\% of client-order fleets, and 98.0\% of these Stalwart fleets have a single supporting IP.
Our fleet rule counts each such self-hosted server as its own fleet: the fleet view counts deployments, not the mail they receive.
Without the Stalwart endpoints, 92.8\% of IPs and 86.4\% of fleets decide by preference, so the even fleet split is largely a statement about one MTA.

\begin{figure}[t]
\centering
\includegraphics[width=\columnwidth]{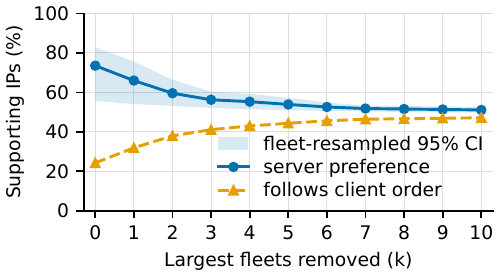}
\caption{\textbf{A few fleets carry the per-IP preference.} Share of supporting IPs (November~16, 2026) that prefer the hybrid or follow the client's order after removing the $k$ largest fleets, starting with nazwa.pl, SiteGround and Brevo. Band: 95\% CI of the preference share when fleets are resampled.}
\Description{Line chart: the server-preference share falls from about three quarters to about one half as the largest fleets are removed, while the client-order share rises.}
\label{fig:topk}
\end{figure}

On the other side, a few large fleets hold many of the supporting IPs.
The nazwa.pl fleet holds 23.9\% of the supporting IPs, SiteGround 12.2\% and Brevo 4.9\%, together 40.9\%, and the majority of each prefers the hybrid.
\autoref{fig:topk} plots the shares of supporting IPs that prefer the hybrid and that follow the client after we remove the $k$ largest fleets, starting with these three.
Removing the three lowers the share of preference from 73.5\% to 56.3\%, and removing the ten largest lowers it to 51.1\%.

\paragraph{How certain is the per-IP share?}
We probed every candidate, so the per-IP share carries no sampling error; what it depends on is the few fleets that hold many addresses.
\emph{First}, resampling whole fleets rather than addresses gives an interval of 55.6--82.9\% (band in \autoref{fig:topk}).
\emph{Second}, the supporting IPs are spread as if over only 13.2 fleets of equal size.

By domain, the picture changes again: of the 15,211,400 domains in our zone files whose most-preferred MX addresses are all supporting IPs, 99.24\% are served only by servers that prefer the hybrid and 0.73\% only by servers that follow the client.
Ten providers serve 93.85\% of these domains.

\subsection{What separates the two groups}

\paragraph{Software}
The policy follows software lines (right-hand columns of \autoref{tab:who}, where preference counts any X25519 status).
Stalwart follows the client on 99.99\% of its supporting IPs, KumoMTA on 100.00\% and OpenSMTPD on 99.35\%.
Stalwart's documentation states that its group list cannot be configured and that the client's order decides, and KumoMTA's inbound listener uses the default configuration of rustls, which selects the first group the client lists~\cite{stalwartdocs,kumomtasrc,rustlssrc}.
In contrast, Exim with a cPanel banner, other Exim, Brevo and Haraka prefer the hybrid on 99.82--100.00\% of their supporting IPs.
So does most of Postfix: 90.83\% of its supporting IPs prefer the hybrid (88.09\% with X25519 confirmed), and 9.17\% follow the client.

\paragraph{TLS implementation}
The ServerHello itself hints at the TLS implementation underneath.
Among the supporting IPs whose ServerHello puts the supported\_versions extension before key\_share, 98.2\% prefer the hybrid (any X25519 status), while 98.5\% of those with the opposite order follow the client.
On loopback servers, OpenSSL~3.5 and Go~1.26 with their default settings use the first order and request the hybrid by \HRR, whereas rustls~0.23 uses the second and follows the client~\cite{openssl35groups,gosrc,rustlssrc}.
This is consistent with the split coming largely from the defaults of the TLS library rather than from per-server configuration.

A minority does reflect configuration or mixed deployments.
Of the 664 Postfix endpoints that follow the client, 660 use the first order, as do all 6,579 that prefer the hybrid.
On loopback, OpenSSL follows the client once a plain list of groups replaces its default, and then takes a group whose key share was sent rather than ask for another~\cite{openssl35groups}.
The 0.9\% of \autoref{tab:policy} do the same under \pfour, and 894 of these 897 endpoints use the first order.
We find 288 endpoints whose banner names Google, a wider set than the Google MX hosts of \autoref{tab:who}, that use the second order and still prefer the hybrid.
Within one large hosting organization, 55.2\% of supporting IPs prefer the hybrid and 44.8\% follow the client.

\subsection{How stable are the labels?}

A label describes how a server answered our probes from one vantage point, on one day.
We therefore checked in five ways how reproducible it is.

\emph{First}, at the end of the run, 1,565 randomly chosen candidates received \ptwo and \pthree again, and all 1,510 informative pairs from endpoints with a policy agreed with the first answers.
\emph{Second}, we re-probed 1,097 of the 1,932 endpoints with the rare policy of choosing the hybrid only when its key share was sent: 1,093 labels were reproduced and 3 changed.
The mirror image of its answer pattern, which two alternating backends would produce as often, appeared 2 times.
\emph{Third}, the order of the probes did not change the split between preference and client order ($\chi^2 = 14.81$, 9 degrees of freedom, $p = 0.096$ over four categories of \autoref{tab:policy}; $\chi^2 = 4.79$, 6 degrees of freedom, $p = 0.57$ over the three policies).
\emph{Fourth}, 1,990 probed endpoints (2.0\%) showed more than one certificate, extension order or group list across their probes, as different backends would; leaving them out moves the 73.5\% to 74.5\%.
\emph{Finally}, the two earlier runs, nine days and one day before, agree with this one: 99.91\% of the 57,970 and 99.99\% of the 62,992 endpoints with a policy in both runs kept it, and their weighted preference shares are 73.2\% and 73.1\%.

In summary, most supporting IPs prefer the hybrid and request it with an \HRR, about a quarter follow the client, and by fleet the two policies are about even, while by domain the server decides almost everywhere.
What a sender obtains therefore depends both on which of these servers it reaches and on what its own ClientHello offers (\autoref{sec:senders}).

%% file: tables/policy.tex
\begin{table}[t]
\small
\caption{\textbf{Most supporting IPs prefer the hybrid; by fleet, about half follow the client.} Selection policy of supporting IPs (PQ-capable endpoints) in the paired run of November~16, 2026: share of IPs, its 95\% CI when fleets are resampled, and the share of fleets whose majority has the policy.}
\label{tab:policy}
\setlength{\tabcolsep}{4pt}
\begin{tabular}{@{}lrrr@{}}
\toprule
 & \multicolumn{2}{c}{IPs (\%)} & Fleets \\
\cmidrule(lr){2-3}
Policy & share & fleet CI & (\%) \\
\midrule
Preference, X25519 confirmed & 73.5 & 55.6--82.9 & 46.5 \\
Preference, X25519 unknown & 2.2 &  & 1.6 \\
Preference, no X25519 & 0.02 &  & 9 fleets \\
Client order & 24.3 & 15.0--41.9 & 51.9 \\
Classical preference & 0.007 &  & 5 fleets \\
\midrule
\multicolumn{4}{@{}l}{\emph{Asks for a group that has no key share?}} \\
 & by \HRR & no &  \\
Prefers the hybrid (\pthree) & 73.7 & 2.0 &  \\
Follows the client (\pfour) & 23.3 & 0.9 &  \\
\bottomrule
\end{tabular}

\vspace{3pt}\raggedright The upper rows add up to all supporting IPs; shares are rounded separately. Every candidate was probed, so the IP shares carry no sampling interval; the fleet CI shows how far they depend on which fleets are present. \emph{X25519 confirmed}: the server also supports X25519. Lower panel: shares of all supporting IPs, at any X25519 status.
\end{table}

%% file: sections/senders.tex
\section{What Senders Get}\label{sec:senders}

We now turn to the sender.
Which group a connection ends on depends on the receiver's policy (\autoref{sec:decides}) and on the sender's ClientHello together.
In this section, we answer our third question: what does each class of sender offer obtain across the receivers we measured, and at what cost?
We look in turn at the default offer, at three offers that depart from it, and at requiring the hybrid.

\paragraph{Methodology}
For the default offer, the snapshot of November~1, 2026 measures the outcome directly.
Three other offers are our probes \ptwo, \pthree and \pfour themselves, so the paired run of November~16 measured which supporting IPs return the hybrid to them (\autoref{sec:decides}).
Only the scaling to all TLS~1.3 endpoints is arithmetic: we multiply that share of supporting IPs by the share of TLS~1.3 endpoints that chose the hybrid in the snapshot.
Looking up each endpoint that chose the hybrid on November~1 by its address in the paired run instead changes these estimates by at most 0.19 percentage points.

Note that these estimates describe receivers, not senders: we did not observe which ClientHello real sending MTAs use.
\autoref{tab:senders} therefore lists classes of offers, together with software whose documented default sends each class, rather than their share of mail.
Two further rows are modeled, not probed: K5 sends only the hybrid key share, and K0 offers no hybrid group.

\input{tables/senders}

\paragraph{The default offer reaches every supporting server}
We begin with the default offer (K1): the sender lists \hybrid first and sends key shares for \hybrid and X25519, as Go, OpenSSL and rustls do by default.
Such a sender obtains the hybrid wherever it is supported, at 8.93\% of TLS~1.3 endpoints.
It pays an extra round trip only at servers that pick a NIST curve, for which it sent no key share.
On November~1, 5.08\% of TLS~1.3 handshakes ended on such a curve, which under this offer requires an \HRR by construction.
The paired run logged this \HRR directly: among the control endpoints, which lack the hybrid, 987 of the 15,335 that completed TLS~1.3 under \pone met it (6.4\%).

\paragraph{Other offers lose servers or pay round trips}
What does a sender lose when it departs from the default offer?

\emph{Listing X25519 first.}
A sender of class K2 lists X25519 first but still sends both key shares, as our probe \ptwo does; no documented default sends this offer.
It obtains the hybrid at an estimated 6.76\% of TLS~1.3 endpoints instead of 8.93\%.
The servers it loses are those that follow the client's order, 24.3\% of supporting IPs: they answer it with X25519.

\emph{Sending only an X25519 key share.}
A sender of class K3 saves bytes by sending only an X25519 key share, as \pthree does and as rustls does when built without its post-quantum preference~\cite{rustls023notes}.
It obtains the hybrid at an estimated 6.58\% of TLS~1.3 endpoints, all at servers that enforce their preference with an \HRR, 73.7\% of supporting IPs.
Each of these hybrid handshakes thus costs a round trip: on the same server, the handshake with the \HRR took a median of 1.02 round-trip times, or 72~ms, longer than the one without.

\emph{The default Postfix~3.11 offer.}
A default Postfix~3.11 sender lists \hybrid first but sends only an X25519 key share (K4)~\cite{postfixpostconf,park2026pqsmtp}; our probe \pfour sends this offer.
It obtains the hybrid at an estimated 8.67\% of TLS~1.3 endpoints: 97.05\% of supporting IPs answered \pfour with the hybrid, every one of them after an \HRR.
Besides the servers that enforce their preference, 96.15\% of the client-order servers request the hybrid, because it is the client's first group.
The offer loses the servers that choose the hybrid only when its key share is present (4 of the 1,928 with an answer returned it) and the client-order servers that take the X25519 key share instead, mostly Postfix (4 of its 663 client-order endpoints with an answer returned it).

For these senders, the receiver's policy thus decides twice: whether the hybrid is used at all, and whether it costs a round trip.
A handshake that met an \HRR rarely failed: 65 of the 71,706 under \pthree did not complete, and 46 of 94,498 under \pfour (0.09\% and 0.05\%).

\paragraph{Requiring the hybrid}
Finally, we consider a sender that requires the hybrid, offering \hybrid as its only group and TLS~1.3 only (R in \autoref{tab:senders}).
Such a sender obtains the hybrid wherever the default offer did, and it fails at the other 91.07\% of TLS~1.3 endpoints.
It also fails at every server that speaks only TLS~1.2, and TLS~1.2 made up 20.00\% of the successful handshakes on November~1.

Where it fails, it usually fails cleanly.
Among 20,000 control endpoints without hybrid support, 95.5\% answered \preq with an explicit TLS alert.
Note that \preq is narrower than \pone (TLS~1.3 only, fewer cipher suites), so such a failure means that the server either lacks the hybrid or rejects a narrow TLS~1.3-only ClientHello.
Because hybrid support rarely disappeared within the week we can follow (\autoref{sec:deployment}), a sender that remembers which receivers chose the hybrid would seldom be refused by them.

Taken together, the receivers we measured reward one sender configuration, hybrid first with both key shares: every other offer loses servers, pays round trips, or fails elsewhere.
Obtaining the hybrid, however, settles only the key exchange; we next look at what sits beside it.

%% file: tables/senders.tex
\begin{table*}[t]
\small
\caption{\textbf{Only a sender that lists the hybrid first and sends both key shares obtains it at every supporting server, without adding a round trip or failing elsewhere.} Share of the TLS~1.3 endpoints of November~1, 2026 that would negotiate \hybrid under each class of sender ClientHello (H: \hybrid, X: X25519; group order; key shares). K1, the default offer, is measured. K2, K3 and K4 are our probes \ptwo, \pthree and \pfour: the share of supporting IPs that returned \hybrid on November~16, times the share of K1. R equals K1, and K5 and K0 are modeled. The last column lists software whose documented default sends that class; it is not a measurement of senders.}
\label{tab:senders}
\setlength{\tabcolsep}{4pt}
\begin{tabular}{@{}l l r >{\raggedright\arraybackslash}p{0.27\textwidth} l >{\raggedright\arraybackslash}p{0.25\textwidth}@{}}
\toprule
Class & Offer & Hybrid (\%) & \HRR at & Basis & Documented default \\
\midrule
K1 (= \pone) & H, X; H + X & 8.93 & NIST-preferring servers & measured & Go~1.24, OpenSSL~3.5, rustls~0.23~\cite{go124notes,openssl35groups,rustls023notes} \\
K2 (= \ptwo) & X, H; X + H & 6.76 & NIST-preferring servers & \ptwo, scaled & -- \\
K3 (= \pthree) & X, H; X & 6.58 & servers that request the hybrid by \HRR, NIST-preferring & \pthree, scaled & rustls~0.23 without its PQ preference~\cite{rustls023notes} \\
K4 (= \pfour) & H, X; X & 8.67 & every server that returns the hybrid, NIST-preferring & \pfour, scaled & Postfix~3.11~\cite{postfixpostconf,park2026pqsmtp} \\
K5 & H, X; H & 8.93 & every server that does not choose \hybrid & model & -- \\
K0 & X; X & 0.00 & NIST-preferring servers & model & Postfix~3.10, Exim with GnuTLS, three large senders~\cite{postfixpostconf,gnutlspriority,park2026pqsmtp} \\
R & H only; H & 8.93 & none (fails at all others) & as K1 & -- \\
\bottomrule
\end{tabular}
\end{table*}

%% file: sections/security.tex
\section{Security Context}\label{sec:security}

A sender that obtains the hybrid protects the recorded session.
Whether the server it reached is authentic, whether the sender insists on TLS at all, and what else the server accepts are decided elsewhere.
In this section, we look in turn at how many mail servers the hybrid covers, the legacy options and certificates of its supporters, and the domains that require authenticated TLS.

\paragraph{Where the hybrid sits among mail servers}
We begin with all 1,704,545 endpoints that answered the default-offer scan of November~1, 2026, not only those that speak TLS~1.3.
For 249,728 of them (14.65\%), the answer was a refused connection or an unreachable-host error.
Another 142,876 (8.38\%) accepted the connection but did not offer STARTTLS, so mail to them crosses the hop in plaintext whatever the sender offers.
A further 43,422 (2.55\%) failed in the SMTP dialogue or the TLS handshake, and the remaining 1,268,519 (74.42\%) completed TLS.
Of these handshakes, 1,177,847 ended on a classical group with forward secrecy and 90,672 on the hybrid, which is 7.15\% of TLS handshakes and 5.32\% of answering endpoints.

\paragraph{Legacy settings and certificates}
Supporting the hybrid does not mean refusing old options.
Of the 43,597 endpoints that supported the hybrid on August~29, 55.48\% completed a handshake with static RSA key exchange, which has no forward secrecy, when a scan of August~27 offered only that.
When a scan of August~24 offered only TLS~1.0, 8.47\% completed that handshake.
These options matter only to senders that offer them.

The same servers authenticated with classical certificates.
On August~29, 55.39\% of them presented an RSA-2048 key and 31.95\% a P-256 key.
In the four support scans from May to August (105,915 handshakes), we observed no leaf certificate with a post-quantum key or signature.
Note that our ClientHello advertises no post-quantum signature scheme and no server name, so a server holding both kinds of certificate would present its classical one.
A classical certificate does not weaken the hybrid's protection of recorded sessions, although breaking its key later would allow an active attacker to impersonate the server from then on.

\paragraph{Requiring authenticated TLS}
Finally, a receiving domain can require authenticated TLS from senders with MTA-STS or DANE~\cite{rfc8461,rfc7672}, which is what protects a message from an active attacker today.
For most domains that enforce MTA-STS, a sender cannot yet count on the hybrid.
In our MTA-STS data of November~9, 2026 (com, net, org and se), 57,027 domains published a policy in enforce mode.
For 7.27\% of them, every IPv4 address of their most-preferred MX hosts chose the hybrid in the scan of November~1.
For 73.51\%, the scan observed every such address and none chose it.
Counting the addresses that the scan did not observe as hybrid raises the first share to at most 22.69\%.

Neither mechanism can name a key-exchange group.
A domain therefore cannot ask senders to use the hybrid, and a sender cannot learn in advance which receivers would choose it; \autoref{sec:discussion} returns to this gap.

In summary, the hybrid is only one property of the hop.

%% file: sections/validity.tex
\section{Validity}\label{sec:validity}

\begin{table*}[t]
\small
\caption{\textbf{Prior measurements of hybrid key exchange observe support or default choice, not who decides.} Each study's protocol, unit, number of rounds, the offers it used and whether it observes \HRR use; ``vary'' means the same endpoint received offers that differ in group order or key shares.}
\label{tab:related}
\setlength{\tabcolsep}{3pt}
\begin{tabular}{@{}l l l c l c@{}}
\toprule
Study & Proto. & Unit & Rounds & Offers & \HRR \\
\midrule
Schaumann~\cite{schaumann2026smtppqc} & SMTP & server & one & hybrid only & no \\
Loizou, Ghadafi~\cite{loizou2026ukpqtls} & SMTP & organization & one & PQ groups & no \\
Park et al.~\cite{park2026pqsmtp} & SMTP & domain & three & four, not varied & no \\
Wickramasinghe et al.~\cite{wickramasinghe2026mindgap} & HTTPS & domain & three & all, then each & no \\
Cloudflare~\cite{cloudflare2026autokex} & HTTPS & origin & daily & one per group & aggregate \\
This paper & SMTP & IP, fleet, domain & seven + three & vary & yes \\
\bottomrule
\end{tabular}
\end{table*}

We now discuss the limits of our measurements: for each limit, what we did about it and what remains.

\paragraph{One vantage point, IPv4 only}
All scans ran from one network, and the labels of \autoref{sec:decides} describe how servers answered connections from it.
Servers that treat clients differently by source address, or that are reachable only over IPv6, are outside our view.
We re-probed endpoints within the run and compared it with two earlier runs, nine days and one day before (\autoref{sec:decides}).
We did not, however, probe from a second vantage point.

\paragraph{The address list}
Our address list derives from OpenINTEL's MX measurements and does not contain every MX address.
For some providers it holds only part of their mail servers, for example 127 of the 423 Google MX addresses.

\paragraph{Inferences}
Fleets, software classes with their versions, providers and the two hosting classes are proxies (\autoref{sec:method}).
In particular, the fleet rule counts each self-hosted server as its own fleet.
This is why we report per-IP and per-fleet estimates side by side (\autoref{sec:decides}) and show how much the largest fleets weigh (\autoref{fig:topk}).
Calling a choice a preference also requires that the server supports X25519; we take this from the server's own list where available and otherwise from a scan six days earlier.

\paragraph{What we cannot say}
Our results describe receivers.
They do not tell how many senders use each offer, how much mail is protected, or whether servers answer differently to other vantage points, over IPv6, or to ClientHellos that carry a server name.
Two further measurements would extend these results: repeating the paired run over a longer period, and observing sender ClientHellos at cooperating receivers, for which \autoref{sec:senders} and \autoref{sec:discussion} now rest on documentation.

%% file: sections/related.tex
\section{Related Work}\label{sec:related}

In this section, we discuss prior measurements of hybrid key exchange on mail servers and on the web, and earlier work on transport security for email.
\autoref{tab:related} compares the measurements of hybrid key exchange with ours.

\paragraph{Post-quantum key exchange on SMTP}
Three studies measured hybrid support on mail servers in fixed domain panels: Schaumann on the MX servers of the Tranco top million in January 2026~\cite{schaumann2026smtppqc}, Loizou and Ghadafi on the highest-priority MX hosts of 4,665 UK organizations in June~\cite{loizou2026ukpqtls}, and Park et al.\ on the mail paths of Tranco domains in three snapshots in August and September~\cite{park2026pqsmtp}.
These studies show that support exists and is driven largely by providers, and Park et al.\ also found that Google, Yahoo and Mailgun offered no post-quantum group when sending.

Each of these studies, however, offers the hybrid alone or among other groups in one fixed order.
None can therefore separate a server's preference from the client's order, and none measures \HRR use (\autoref{tab:related}).
In contrast, we scan the IPv4 addresses of all MX hosts in an OpenINTEL-derived list and follow support over seven scans, and we vary order and key shares on the same endpoints to separate who decides.

\paragraph{Post-quantum key exchange on the web}
On HTTPS, Wickramasinghe et al.\ separated the group a server chooses by default from the groups it supports, over three rounds and eleven vantage points~\cite{wickramasinghe2026mindgap}.
They did not, however, vary the client's order or key shares.
Cloudflare reports that about a tenth of its customers' origin servers support \hybrid, and states that it measures support rather than preference~\cite{cloudflare2026radarorigin}.
It also observed that many origins accept an X25519 key share without requesting the hybrid, which led it to change which key share its client sends first~\cite{cloudflare2026autokex}.
Other web studies count hybrid handshakes, offering each group in turn~\cite{warburton2025f5pqc} or under browser and library defaults~\cite{dubey2026pqreadiness}, or show that one session reveals less than a server supports~\cite{delgado2026pqobservability}.

Our results suggest that SMTP differs from many web origins in this respect: most supporting IPs do request the hybrid when the client sends only an X25519 key share.

\paragraph{Transport security for email}
Earlier measurements showed that STARTTLS is widely deployed but rarely authenticated, and that an active attacker can strip it~\cite{durumeric2015snow,foster2015security,holz2016tlswild}.
Later work showed that DANE for SMTP is deployed by few domains and often misconfigured~\cite{lee2020dane}.
Our study is complementary: it adds the key-exchange group to this picture.
The hybrid protects recorded sessions; it does not protect against the active attacks that these works describe.

%% file: sections/discussion.tex
\section{Discussion}\label{sec:discussion}

Who could change what a sender obtains?
Our measurements describe receivers; combined with what is documented about senders, they point to a few parties, which we go through in turn.
The changes below follow from the server behavior we measured; we did not evaluate any of them.

\paragraph{Sending MTAs and TLS libraries}
Because most supporting IPs prefer the hybrid and request it when needed (\autoref{sec:decides}), a sender that departs from the default offer loses the hybrid at client-order servers or pays a round trip at preferring ones.
Go's TLS library, OpenSSL~3.5 and rustls already send the default offer, which obtains the hybrid at 8.93\% of TLS~1.3 endpoints without an extra round trip~\cite{go124notes,openssl35groups,rustls023notes}.
Other software departs from it.
According to its documentation, a default Postfix~3.11 sender lists \hybrid first, and Park et al.\ observed that it sends only an X25519 key share~\cite{postfixpostconf,park2026pqsmtp}.
Such a sender obtains the hybrid at 8.67\% of TLS~1.3 endpoints, each time after an \HRR (\autoref{tab:senders}).
Postfix~3.10 and Exim built with GnuTLS offer no hybrid group by default, and three large senders that Park et al.\ tested offered no post-quantum group~\cite{postfixpostconf,gnutlspriority,park2026pqsmtp}.

We propose that MTA maintainers adopt the default offer for outbound SMTP, sending key shares for both \hybrid and X25519, and that large senders enable it.
This changes the sender alone and costs bytes, a ClientHello of 1,453 instead of 233 bytes in our probes, not round trips.

\paragraph{MTAs that follow the client}
Servers that follow the client's order let each sender's list decide the group.
They make up 24.3\% of supporting IPs and are mostly Stalwart installations (85.4\% of them).
Stalwart uses rustls, whose servers select the first group the client lists~\cite{stalwartdocs,stalwartsrc,rustlssrc}.
A server-side preference in these implementations, offered by the TLS library or exposed by the MTA, would extend the hybrid to senders that list a classical group first, without any change on the sending side.

\paragraph{Large providers}
One platform serves a large number of domains and, on the endpoints we scanned, gives no sender the hybrid.
Microsoft~365 held an MX host of 9,752,328 domains in our zone files of November~9, 2026.
All 259 Microsoft~365 endpoints in our address list ended on P-384 (\autoref{sec:deployment}).
Enabling the hybrid on this one platform would change what these domains receive.

\paragraph{Standards}
A sender that requires the hybrid today fails at most servers (\autoref{sec:senders}).
MTA-STS and DANE can require authenticated TLS but cannot name a key-exchange group (\autoref{sec:security}).
A receiver-side signal that the hybrid is available, for example an extension of MTA-STS or DANE by the IETF working groups that maintain them, would let senders insist on it where it exists without failing elsewhere.

Only when \emph{both} ends do their part does a message cross the hop under the hybrid: the receiving server must support and select \hybrid, and the sending server must offer it.

%% file: sections/conclusion.tex
\section{Conclusion}\label{sec:conclusion}

We examined who chooses hybrid post-quantum key exchange on the servers that receive email, by scanning IPv4 mail servers and varying only the order and key shares of our ClientHellos.

We find that support for the hybrid grew more than fivefold between May and November 2026, but support does not say who chooses it.
In our paired run of November~16, 2026, most supporting IPs prefer the hybrid themselves and request it with an \HRR when needed, while about half of the fleets, most of them a single endpoint running Stalwart, follow the client's order.
Whether a message crosses the sender-to-MX hop under the hybrid therefore depends on \emph{both} ends: receivers set the ceiling, 8.93\% of TLS~1.3 endpoints on November~1, and the sender's offer decides how much of it the sender reaches and at what cost.

Even then, the hybrid only protects recorded traffic on that hop against later decryption.

%% file: sections/appendix-ethics.tex
\section{Ethics}\label{sec:ethics}

Our primary ethical concern is the load that our connections place on mail servers.
In this appendix, we describe what a connection does, how operators can identify us and opt out, and how we limit the load.

\paragraph{No mail is sent}
First of all, we have not sent any email to the mail servers.
Each connection reads the server's greeting, sends EHLO and STARTTLS, completes the TLS handshake, sends EHLO again and QUIT.
It never issues MAIL, RCPT or DATA, so no message is submitted and no mailbox is addressed.
We only record what the server presents in the SMTP dialogue and the TLS handshake.

\paragraph{Identification and opt-out}
We follow the principles of the Menlo Report~\cite{dittrich2012menlo} and the scanning practices of Durumeric et al.~\cite{durumeric2013zmap}.
We registered a PTR record for the address of our scanner; it names a host that runs a web page explaining the purpose of our STARTTLS measurements and how mail-server operators can opt out.
The scanner announces the same host name in EHLO.
During the measurement period, we received seven opt-out requests by email and excluded their domains and IP addresses from the measurement.
We remove the entries of our opt-out list from the address list before every scan and check them again at the start of each paired run; the run of November~16 read the list again before each of its rounds.

\paragraph{Load}
The daily scan makes one connection attempt per address and day, without retries.
On the day of a paired run, a probed endpoint receives five connections in total.
An endpoint that the fifth round probes again receives up to nine.

The paired runs also limit how fast they open connections.
They open at most 120 new connections per second in total.
Into any /16 prefix, they open at most 2.0 per second.
The two earlier runs also probed at most 500 candidates per /16; the run of November~16 probed every candidate, which under the per-/16 limit took 14.2~hours.
We did not observe signs of throttling in any /16.
We added these limits after an earlier run without them went largely unanswered at one hosting provider; we do not use that run.

\paragraph{Data}
Our measurements involve no human subjects and no personally identifiable information.
We keep per-address results private and release only aggregates (Appendix~\ref{app:openscience}).

%% file: sections/appendix-openscience.tex
\section{Open Science}\label{app:openscience}

We will make two artifacts publicly available.
\emph{First}, our measurement code: the scanner with its probe profiles, the stored ClientHello references, the classifier that turns a server's answers into a policy, and the loopback tests of \autoref{sec:method}.
\emph{Second}, our analysis code and its results: the scripts that compute the results, tables and figures of this paper, and the aggregate tables behind them.

The domain names come from zone files that registries share with researchers, so we cannot redistribute them.

%% file: sections/appendix-genai.tex
\section{Generative AI}\label{app:genai}

We used generative AI tools throughout this work; for this manuscript, we used Claude Code (versions 2.1.302 to 2.1.322), which assisted with planning the analyses; with the code that runs the probes, processes the scan data and runs the tests; and with restructuring, editing and adversarially reviewing the text.
No server in our results was labeled by a language model: software classes, fleets, providers and server policies come from fixed rules (\autoref{sec:method}).
We checked the numbers in this paper against the outputs of the analysis, and the quotes and the statements about prior work against their sources.
We take full responsibility for the text, the references, the claims, and the artifacts.

%% file: paper.bbl

\begin{thebibliography}{35}


\ifx \showCODEN    \undefined \def \showCODEN     #1{\unskip}     \fi
\ifx \showDOI      \undefined \def \showDOI       #1{#1}\fi
\ifx \showISBNx    \undefined \def \showISBNx     #1{\unskip}     \fi
\ifx \showISBNxiii \undefined \def \showISBNxiii  #1{\unskip}     \fi
\ifx \showISSN     \undefined \def \showISSN      #1{\unskip}     \fi
\ifx \showLCCN     \undefined \def \showLCCN      #1{\unskip}     \fi
\ifx \shownote     \undefined \def \shownote      #1{#1}          \fi
\ifx \showarticletitle \undefined \def \showarticletitle #1{#1}   \fi
\ifx \showURL      \undefined \def \showURL       {\relax}        \fi
\providecommand\bibfield[2]{#2}
\providecommand\bibinfo[2]{#2}
\providecommand\natexlab[1]{#1}
\providecommand\showeprint[2][]{arXiv:#2}

\bibitem[Ahmad et~al\mbox{.}(2026)]%
        {cloudflare2026autokex}
\bibfield{author}{\bibinfo{person}{Suleman Ahmad}, \bibinfo{person}{Yawar
  Jamal}, {and} \bibinfo{person}{Alex Krivit}.}
  \bibinfo{year}{2026}\natexlab{}.
\newblock \bibinfo{title}{Automatic Key Exchange: faster, post-quantum secure
  origin handshakes for 45 billion daily connections (and counting)}.
\newblock \bibinfo{howpublished}{The Cloudflare Blog}.
\newblock
\urldef\tempurl%
\url{https://blog.cloudflare.com/automatic-key-exchange-for-origins/}
\showURL{%
\tempurl}
\newblock
\shownote{Posted 2026-09-08. Accessed 2026-11-11}.


\bibitem[Ashiq et~al\mbox{.}(2025)]%
        {ashiq2025mtasts}
\bibfield{author}{\bibinfo{person}{Md.~Ishtiaq Ashiq}, \bibinfo{person}{Tobias
  Fiebig}, {and} \bibinfo{person}{Taejoong Chung}.}
  \bibinfo{year}{2025}\natexlab{}.
\newblock \showarticletitle{Unraveling the Complexities of {MTA-STS} Deployment
  and Management in Securing Email}. In \bibinfo{booktitle}{\emph{Proceedings
  of the ACM Internet Measurement Conference (IMC)}}.
\newblock


\bibitem[Belson et~al\mbox{.}(2026)]%
        {cloudflare2026radarorigin}
\bibfield{author}{\bibinfo{person}{David Belson}, \bibinfo{person}{Mingwei
  Zhang}, \bibinfo{person}{Andr{\'e} Jesus}, \bibinfo{person}{Suleman Ahmad},
  \bibinfo{person}{Sabina Zejnilovic}, \bibinfo{person}{Thibault Meunier},
  {and} \bibinfo{person}{Mari Galicer}.} \bibinfo{year}{2026}\natexlab{}.
\newblock \bibinfo{title}{Bringing more transparency to post-quantum usage,
  encrypted messaging, and routing security}.
\newblock \bibinfo{howpublished}{The Cloudflare Blog}.
\newblock
\urldef\tempurl%
\url{https://blog.cloudflare.com/radar-origin-pq-key-transparency-aspa/}
\showURL{%
\tempurl}
\newblock
\shownote{Posted 2026-02-27. Accessed 2026-11-11}.


\bibitem[Delgado(2026)]%
        {delgado2026pqobservability}
\bibfield{author}{\bibinfo{person}{José~Luis Delgado}.}
  \bibinfo{year}{2026}\natexlab{}.
\newblock \bibinfo{title}{Observability for Post-Quantum TLS Readiness: A
  Multi-Surface Evidence Framework}.
\newblock
\newblock
\showeprint[arxiv]{2605.02978}~[cs.CR]
\urldef\tempurl%
\url{https://arxiv.org/abs/2605.02978}
\showURL{%
\tempurl}


\bibitem[Dittrich and Kenneally(2012)]%
        {dittrich2012menlo}
\bibfield{author}{\bibinfo{person}{D. Dittrich} {and} \bibinfo{person}{E.
  Kenneally}.} \bibinfo{year}{2012}\natexlab{}.
\newblock \bibinfo{title}{The {Menlo Report}: Ethical Principles Guiding
  Information and Communication Technology Research}.
\newblock
\newblock
\newblock
\shownote{\url{https://www.dhs.gov/sites/default/files/publications/CSD-MenloPrinciplesCORE-20120803_1.pdf}}.


\bibitem[Dubey and Varshney(2026)]%
        {dubey2026pqreadiness}
\bibfield{author}{\bibinfo{person}{Vanishka~Mohan Dubey} {and}
  \bibinfo{person}{Gaurav Varshney}.} \bibinfo{year}{2026}\natexlab{}.
\newblock \bibinfo{title}{Measurement Study of Post-Quantum Readiness of
  Internet: 2026}.
\newblock
\newblock
\showeprint[arxiv]{2606.16473}~[cs.CR]
\urldef\tempurl%
\url{https://arxiv.org/abs/2606.16473}
\showURL{%
\tempurl}


\bibitem[Dukhovni and Hardaker(2015)]%
        {rfc7672}
\bibfield{author}{\bibinfo{person}{V. Dukhovni} {and} \bibinfo{person}{W.
  Hardaker}.} \bibinfo{year}{2015}\natexlab{}.
\newblock \bibinfo{title}{{SMTP Security via Opportunistic DNS-Based
  Authentication of Named Entities (DANE) Transport Layer Security (TLS)}}.
\newblock \bibinfo{howpublished}{RFC 7672}.
\newblock
\urldef\tempurl%
\url{https://doi.org/10.17487/RFC7672}
\showDOI{\tempurl}


\bibitem[Durumeric et~al\mbox{.}(2015)]%
        {durumeric2015snow}
\bibfield{author}{\bibinfo{person}{Zakir Durumeric}, \bibinfo{person}{David
  Adrian}, \bibinfo{person}{Ariana Mirian}, \bibinfo{person}{James Kasten},
  \bibinfo{person}{Elie Bursztein}, \bibinfo{person}{Nicolas Lidzborski},
  \bibinfo{person}{Kurt Thomas}, \bibinfo{person}{Vijay Eranti},
  \bibinfo{person}{Michael Bailey}, {and} \bibinfo{person}{J.~Alex Halderman}.}
  \bibinfo{year}{2015}\natexlab{}.
\newblock \showarticletitle{Neither Snow Nor Rain Nor {MITM} ... An Empirical
  Analysis of Email Delivery Security}. In
  \bibinfo{booktitle}{\emph{Proceedings of the ACM Internet Measurement
  Conference (IMC)}}.
\newblock


\bibitem[Durumeric et~al\mbox{.}(2013)]%
        {durumeric2013zmap}
\bibfield{author}{\bibinfo{person}{Zakir Durumeric}, \bibinfo{person}{Eric
  Wustrow}, {and} \bibinfo{person}{J.~Alex Halderman}.}
  \bibinfo{year}{2013}\natexlab{}.
\newblock \showarticletitle{{ZMap}: Fast {Internet}-Wide Scanning and its
  Security Applications}. In \bibinfo{booktitle}{\emph{Proceedings of the
  USENIX Security Symposium}}.
\newblock


\bibitem[Foster et~al\mbox{.}(2015)]%
        {foster2015security}
\bibfield{author}{\bibinfo{person}{Ian~D. Foster}, \bibinfo{person}{Jon
  Larson}, \bibinfo{person}{Max Masich}, \bibinfo{person}{Alex~C. Snoeren},
  \bibinfo{person}{Stefan Savage}, {and} \bibinfo{person}{Kirill Levchenko}.}
  \bibinfo{year}{2015}\natexlab{}.
\newblock \showarticletitle{{Security by Any Other Name: On the Effectiveness
  of Provider Based Email Security}}. In \bibinfo{booktitle}{\emph{Proceedings
  of the 22nd ACM SIGSAC Conference on Computer and Communications Security
  (CCS)}}. \bibinfo{publisher}{ACM}, \bibinfo{pages}{450--464}.
\newblock
\urldef\tempurl%
\url{https://doi.org/10.1145/2810103.2813607}
\showDOI{\tempurl}


\bibitem[{GnuTLS}({[n.\,d.]})]%
        {gnutlspriority}
\bibfield{author}{\bibinfo{person}{{GnuTLS}}.}
  \bibinfo{year}{[n.\,d.]}\natexlab{}.
\newblock \bibinfo{title}{{GnuTLS} 3.8.13 source, lib/priority.c (supported
  groups of the {NORMAL} priority)}.
\newblock
\newblock
\urldef\tempurl%
\url{https://gitlab.com/gnutls/gnutls/-/blob/3.8.13/lib/priority.c}
\showURL{%
\tempurl}
\newblock
\shownote{Accessed 2026-11-11}.


\bibitem[Hoffman(2002)]%
        {rfc3207}
\bibfield{author}{\bibinfo{person}{P. Hoffman}.}
  \bibinfo{year}{2002}\natexlab{}.
\newblock \bibinfo{title}{{SMTP Service Extension for Secure SMTP over
  Transport Layer Security}}.
\newblock \bibinfo{howpublished}{RFC 3207}.
\newblock
\urldef\tempurl%
\url{https://doi.org/10.17487/RFC3207}
\showDOI{\tempurl}


\bibitem[Holz et~al\mbox{.}(2016)]%
        {holz2016tlswild}
\bibfield{author}{\bibinfo{person}{Ralph Holz}, \bibinfo{person}{Johanna
  Amann}, \bibinfo{person}{Olivier Mehani}, \bibinfo{person}{Matthias Wachs},
  {and} \bibinfo{person}{Mohamed~Ali Kaafar}.} \bibinfo{year}{2016}\natexlab{}.
\newblock \showarticletitle{{TLS in the Wild: An Internet-wide Analysis of
  TLS-based Protocols for Electronic Communication}}. In
  \bibinfo{booktitle}{\emph{Proceedings of the Network and Distributed System
  Security Symposium (NDSS)}}.
\newblock


\bibitem[{KumoCorp}({[n.\,d.]})]%
        {kumomtasrc}
\bibfield{author}{\bibinfo{person}{{KumoCorp}}.}
  \bibinfo{year}{[n.\,d.]}\natexlab{}.
\newblock \bibinfo{title}{{KumoMTA} source,
  crates/kumo-server-common/src/tls\_helpers.rs}.
\newblock
\newblock
\urldef\tempurl%
\url{https://github.com/KumoCorp/kumomta/blob/main/crates/kumo-server-common/src/tls_helpers.rs}
\showURL{%
\tempurl}
\newblock
\shownote{Accessed 2026-11-17}.


\bibitem[Kwiatkowski et~al\mbox{.}(2026)]%
        {rfc10024}
\bibfield{author}{\bibinfo{person}{K. Kwiatkowski}, \bibinfo{person}{P.
  Kampanakis}, \bibinfo{person}{B.~E. Westerbaan}, {and} \bibinfo{person}{D.
  Stebila}.} \bibinfo{year}{2026}\natexlab{}.
\newblock \bibinfo{title}{{Post-Quantum Traditional (PQ/T) Hybrid Key Agreement
  Mechanisms for TLS 1.3}}.
\newblock \bibinfo{howpublished}{RFC 10024}.
\newblock
\urldef\tempurl%
\url{https://doi.org/10.17487/RFC10024}
\showDOI{\tempurl}


\bibitem[Lee et~al\mbox{.}(2022)]%
        {lee2022dane}
\bibfield{author}{\bibinfo{person}{Hyeonmin Lee}, \bibinfo{person}{Md.~Ishtiaq
  Ashiq}, \bibinfo{person}{Moritz M{\"u}ller}, \bibinfo{person}{Roland van
  Rijswijk-Deij}, \bibinfo{person}{Taekyoung Kwon}, {and}
  \bibinfo{person}{Taejoong Chung}.} \bibinfo{year}{2022}\natexlab{}.
\newblock \showarticletitle{Under the Hood of {DANE} Mismanagement in {SMTP}}.
  In \bibinfo{booktitle}{\emph{Proceedings of the USENIX Security Symposium}}.
\newblock


\bibitem[Lee et~al\mbox{.}(2020)]%
        {lee2020dane}
\bibfield{author}{\bibinfo{person}{Hyeonmin Lee}, \bibinfo{person}{Aniketh
  Girish}, \bibinfo{person}{Roland van Rijswijk-Deij},
  \bibinfo{person}{Taekyoung~Ted Kwon}, {and} \bibinfo{person}{Taejoong
  Chung}.} \bibinfo{year}{2020}\natexlab{}.
\newblock \showarticletitle{A Longitudinal and Comprehensive Study of the
  {DANE} Ecosystem in Email}. In \bibinfo{booktitle}{\emph{Proceedings of the
  USENIX Security Symposium}}.
\newblock


\bibitem[Loizou and Ghadafi(2026)]%
        {loizou2026ukpqtls}
\bibfield{author}{\bibinfo{person}{Konstantinos Loizou} {and}
  \bibinfo{person}{Essam Ghadafi}.} \bibinfo{year}{2026}\natexlab{}.
\newblock \bibinfo{title}{Measuring Post-Quantum TLS Deployment Across UK
  Internet Sectors}.
\newblock
\newblock
\showeprint[arxiv]{2608.02147}~[cs.CR]
\urldef\tempurl%
\url{https://arxiv.org/abs/2608.02147}
\showURL{%
\tempurl}


\bibitem[Margolis et~al\mbox{.}(2018)]%
        {rfc8461}
\bibfield{author}{\bibinfo{person}{D. Margolis}, \bibinfo{person}{M. Risher},
  \bibinfo{person}{B. Ramakrishnan}, \bibinfo{person}{A. Brotman}, {and}
  \bibinfo{person}{J. Jones}.} \bibinfo{year}{2018}\natexlab{}.
\newblock \bibinfo{title}{{SMTP MTA Strict Transport Security (MTA-STS)}}.
\newblock \bibinfo{howpublished}{RFC 8461}.
\newblock
\urldef\tempurl%
\url{https://doi.org/10.17487/RFC8461}
\showDOI{\tempurl}


\bibitem[{National Institute of Standards and Technology}(2024)]%
        {fips203}
\bibfield{author}{\bibinfo{person}{{National Institute of Standards and
  Technology}}.} \bibinfo{year}{2024}\natexlab{}.
\newblock \bibinfo{booktitle}{\emph{{Module-Lattice-Based Key-Encapsulation
  Mechanism Standard}}}.
\newblock \bibinfo{type}{Federal Information Processing Standards Publication}
  FIPS 203. \bibinfo{institution}{National Institute of Standards and
  Technology}.
\newblock
\urldef\tempurl%
\url{https://doi.org/10.6028/NIST.FIPS.203}
\showDOI{\tempurl}


\bibitem[{OpenSSL}({[n.\,d.]})]%
        {openssl35groups}
\bibfield{author}{\bibinfo{person}{{OpenSSL}}.}
  \bibinfo{year}{[n.\,d.]}\natexlab{}.
\newblock \bibinfo{title}{{SSL\_CTX\_set1\_groups\_list}(3), {OpenSSL} 3.5
  manual page}.
\newblock
\newblock
\urldef\tempurl%
\url{https://docs.openssl.org/3.5/man3/SSL_CTX_set1_curves/}
\showURL{%
\tempurl}
\newblock
\shownote{Accessed 2026-11-11}.


\bibitem[Park et~al\mbox{.}(2026)]%
        {park2026pqsmtp}
\bibfield{author}{\bibinfo{person}{Jaehwan Park}, \bibinfo{person}{Sunghyun
  Park}, \bibinfo{person}{Kevin Nam}, {and} \bibinfo{person}{Doowon Kim}.}
  \bibinfo{year}{2026}\natexlab{}.
\newblock \bibinfo{title}{They Will See Johnny's Message: A Measurement Study
  of Post-Quantum Cryptography Across Email Delivery Paths}.
\newblock
\newblock
\showeprint[arxiv]{2610.36145}~[cs.CR]
\urldef\tempurl%
\url{https://arxiv.org/abs/2610.36145}
\showURL{%
\tempurl}


\bibitem[{Postfix}({[n.\,d.]})]%
        {postfixpostconf}
\bibfield{author}{\bibinfo{person}{{Postfix}}.}
  \bibinfo{year}{[n.\,d.]}\natexlab{}.
\newblock \bibinfo{title}{postconf(5): {Postfix} configuration parameters,
  tls\_eecdh\_auto\_curves}.
\newblock
\newblock
\urldef\tempurl%
\url{https://www.postfix.org/postconf.5.html#tls_eecdh_auto_curves}
\showURL{%
\tempurl}
\newblock
\shownote{Accessed 2026-11-11}.


\bibitem[Rescorla(2026)]%
        {rfc9846}
\bibfield{author}{\bibinfo{person}{E. Rescorla}.}
  \bibinfo{year}{2026}\natexlab{}.
\newblock \bibinfo{title}{{The Transport Layer Security (TLS) Protocol Version
  1.3}}.
\newblock \bibinfo{howpublished}{RFC 9846}.
\newblock
\urldef\tempurl%
\url{https://doi.org/10.17487/RFC9846}
\showDOI{\tempurl}


\bibitem[{rustls}(2025)]%
        {rustls023notes}
\bibfield{author}{\bibinfo{person}{{rustls}}.} \bibinfo{year}{2025}\natexlab{}.
\newblock \bibinfo{title}{rustls release notes 0.23.22 and 0.23.27}.
\newblock
\newblock
\urldef\tempurl%
\url{https://github.com/rustls/rustls/releases}
\showURL{%
\tempurl}
\newblock
\shownote{Accessed 2026-11-11}.


\bibitem[{rustls}(2026)]%
        {rustlssrc}
\bibfield{author}{\bibinfo{person}{{rustls}}.} \bibinfo{year}{2026}\natexlab{}.
\newblock \bibinfo{title}{rustls 0.23.46 source, rustls/src/server/hs.rs}.
\newblock
\newblock
\urldef\tempurl%
\url{https://github.com/rustls/rustls/blob/v/0.23.46/rustls/src/server/hs.rs}
\showURL{%
\tempurl}
\newblock
\shownote{Accessed 2026-11-17}.


\bibitem[Schaumann(2026)]%
        {schaumann2026smtppqc}
\bibfield{author}{\bibinfo{person}{Jan Schaumann}.}
  \bibinfo{year}{2026}\natexlab{}.
\newblock \bibinfo{title}{Use of {PQC} in {SMTP} {STARTTLS}}.
\newblock \bibinfo{howpublished}{Signs of Triviality (blog)}.
\newblock
\urldef\tempurl%
\url{https://www.netmeister.org/blog/smtp-pqc.html}
\showURL{%
\tempurl}
\newblock
\shownote{Posted 2026-01-23. Accessed 2026-11-11}.


\bibitem[{Stalwart}({[n.\,d.]})]%
        {stalwartdocs}
\bibfield{author}{\bibinfo{person}{{Stalwart}}.}
  \bibinfo{year}{[n.\,d.]}\natexlab{}.
\newblock \bibinfo{title}{{Stalwart} documentation: {TLS} overview, key
  exchange groups}.
\newblock
\newblock
\urldef\tempurl%
\url{https://stalw.art/docs/server/tls/}
\showURL{%
\tempurl}
\newblock
\shownote{Accessed 2026-11-11}.


\bibitem[{Stalwart Labs}(2026)]%
        {stalwartsrc}
\bibfield{author}{\bibinfo{person}{{Stalwart Labs}}.}
  \bibinfo{year}{2026}\natexlab{}.
\newblock \bibinfo{title}{{Stalwart} 1.1.0 source, crates/common/Cargo.toml}.
\newblock
\newblock
\urldef\tempurl%
\url{https://github.com/stalwartlabs/stalwart/blob/v1.1.0/crates/common/Cargo.toml}
\showURL{%
\tempurl}
\newblock
\shownote{Accessed 2026-12-06}.


\bibitem[{The Go Authors}(2025a)]%
        {go124notes}
\bibfield{author}{\bibinfo{person}{{The Go Authors}}.}
  \bibinfo{year}{2025}\natexlab{a}.
\newblock \bibinfo{title}{{Go} 1.24 Release Notes, crypto/tls}.
\newblock
\newblock
\urldef\tempurl%
\url{https://go.dev/doc/go1.24#cryptotlspkgcryptotls}
\showURL{%
\tempurl}
\newblock
\shownote{Accessed 2026-11-11}.


\bibitem[{The Go Authors}(2025b)]%
        {gosrc}
\bibfield{author}{\bibinfo{person}{{The Go Authors}}.}
  \bibinfo{year}{2025}\natexlab{b}.
\newblock \bibinfo{title}{{Go} source, src/crypto/tls: defaults.go,
  handshake\_client.go and handshake\_server\_tls13.go (go1.24.0; unchanged
  rules in go1.26.0)}.
\newblock
\newblock
\urldef\tempurl%
\url{https://github.com/golang/go/tree/go1.24.0/src/crypto/tls}
\showURL{%
\tempurl}
\newblock
\shownote{Accessed 2026-12-06}.


\bibitem[{Ubuntu}({[n.\,d.]})]%
        {ubuntuexim4}
\bibfield{author}{\bibinfo{person}{{Ubuntu}}.}
  \bibinfo{year}{[n.\,d.]}\natexlab{}.
\newblock \bibinfo{title}{Package exim4-daemon-light, {Ubuntu} 26.04 {LTS}:
  dependencies}.
\newblock
\newblock
\urldef\tempurl%
\url{https://packages.ubuntu.com/resolute/exim4-daemon-light}
\showURL{%
\tempurl}
\newblock
\shownote{Accessed 2026-11-17}.


\bibitem[van Rijswijk-Deij et~al\mbox{.}(2016)]%
        {vanrijswijk2016openintel}
\bibfield{author}{\bibinfo{person}{Roland van Rijswijk-Deij},
  \bibinfo{person}{Mattijs Jonker}, \bibinfo{person}{Anna Sperotto}, {and}
  \bibinfo{person}{Aiko Pras}.} \bibinfo{year}{2016}\natexlab{}.
\newblock \showarticletitle{A High-Performance, Scalable Infrastructure for
  Large-Scale Active {DNS} Measurements}.
\newblock \bibinfo{journal}{\emph{IEEE Journal on Selected Areas in
  Communications}} \bibinfo{volume}{34}, \bibinfo{number}{6}
  (\bibinfo{year}{2016}), \bibinfo{pages}{1877--1888}.
\newblock


\bibitem[Warburton and Heath(2025)]%
        {warburton2025f5pqc}
\bibfield{author}{\bibinfo{person}{David Warburton} {and}
  \bibinfo{person}{Malcolm Heath}.} \bibinfo{year}{2025}\natexlab{}.
\newblock \bibinfo{title}{The 2025 State of Post-Quantum Cryptography ({PQC})
  on the Web}.
\newblock \bibinfo{howpublished}{F5 Labs}.
\newblock
\urldef\tempurl%
\url{https://www.f5.com/labs/articles/the-state-of-pqc-on-the-web}
\showURL{%
\tempurl}
\newblock
\shownote{Published 2025-06-26. Accessed 2026-11-11}.


\bibitem[Wickramasinghe et~al\mbox{.}(2026)]%
        {wickramasinghe2026mindgap}
\bibfield{author}{\bibinfo{person}{Nimesha Wickramasinghe},
  \bibinfo{person}{Frank Li}, \bibinfo{person}{Sanjay Jha}, {and}
  \bibinfo{person}{Arash Shaghaghi}.} \bibinfo{year}{2026}\natexlab{}.
\newblock \showarticletitle{Mind the Gap: Policy vs Reality in Post-Quantum
  {TLS} Deployment}. In \bibinfo{booktitle}{\emph{Proceedings of the ACM
  Internet Measurement Conference (IMC)}}.
\newblock


\end{thebibliography}
